\PassOptionsToPackage{unicode}{hyperref}
\PassOptionsToPackage{hyphens}{url}
\PassOptionsToPackage{dvipsnames,svgnames,x11names}{xcolor}
\documentclass[
  11pt,
]{article}
\usepackage{xcolor}
\usepackage[margin=1in]{geometry}
\usepackage{amsmath,amssymb}
\usepackage{iftex}
\ifPDFTeX
  \usepackage[T1]{fontenc}
  \usepackage[utf8]{inputenc}
  \usepackage{textcomp} 
\else 
  \usepackage{unicode-math} 
  \defaultfontfeatures{Scale=MatchLowercase}
  \defaultfontfeatures[\rmfamily]{Ligatures=TeX,Scale=1}
\fi
\usepackage{lmodern}
\ifPDFTeX\else
\fi
\IfFileExists{upquote.sty}{\usepackage{upquote}}{}
\IfFileExists{microtype.sty}{
  \usepackage[]{microtype}
  \UseMicrotypeSet[protrusion]{basicmath} 
}{}
\makeatletter
\@ifundefined{KOMAClassName}{
  \IfFileExists{parskip.sty}{%
    \usepackage{parskip}
  }{
    \setlength{\parindent}{0pt}
    \setlength{\parskip}{6pt plus 2pt minus 1pt}}
}{
  \KOMAoptions{parskip=half}}
\makeatother
\makeatletter
\ifx\paragraph\undefined\else
  \let\oldparagraph\paragraph
  \renewcommand{\paragraph}{
    \@ifstar
      \xxxParagraphStar
      \xxxParagraphNoStar
  }
  \newcommand{\xxxParagraphStar}[1]{\oldparagraph*{#1}\mbox{}}
  \newcommand{\xxxParagraphNoStar}[1]{\oldparagraph{#1}\mbox{}}
\fi
\ifx\subparagraph\undefined\else
  \let\oldsubparagraph\subparagraph
  \renewcommand{\subparagraph}{
    \@ifstar
      \xxxSubParagraphStar
      \xxxSubParagraphNoStar
  }
  \newcommand{\xxxSubParagraphStar}[1]{\oldsubparagraph*{#1}\mbox{}}
  \newcommand{\xxxSubParagraphNoStar}[1]{\oldsubparagraph{#1}\mbox{}}
\fi
\makeatother

\usepackage{longtable,booktabs,array}
\usepackage{calc} 
\usepackage{etoolbox}
\makeatletter
\patchcmd\longtable{\par}{\if@noskipsec\mbox{}\fi\par}{}{}
\makeatother
\IfFileExists{footnotehyper.sty}{\usepackage{footnotehyper}}{\usepackage{footnote}}
\makesavenoteenv{longtable}
\usepackage{graphicx}
\makeatletter
\newsavebox\pandoc@box
\newcommand*\pandocbounded[1]{
  \sbox\pandoc@box{#1}%
  \Gscale@div\@tempa{\textheight}{\dimexpr\ht\pandoc@box+\dp\pandoc@box\relax}%
  \Gscale@div\@tempb{\linewidth}{\wd\pandoc@box}%
  \ifdim\@tempb\p@<\@tempa\p@\let\@tempa\@tempb\fi
  \ifdim\@tempa\p@<\p@\scalebox{\@tempa}{\usebox\pandoc@box}%
  \else\usebox{\pandoc@box}%
  \fi%
}
\def\fps@figure{htbp}
\makeatother

\NewDocumentCommand\citeproctext{}{}

\makeatletter
 \let\@cite@ofmt\@firstofone
 \def\@biblabel#1{}
 \def\@cite#1#2{{#1\if@tempswa , #2\fi}}
\makeatother
\newlength{\cslhangindent}
\newlength{\csllabelwidth}
\newenvironment{CSLReferences}[2] 
 {\begin{list}{}{%
  \setlength{\itemindent}{0pt}
  \setlength{\leftmargin}{0pt}
  \setlength{\parsep}{0pt}
  \ifodd #1
   \setlength{\leftmargin}{\cslhangindent}
   \setlength{\itemindent}{-1\cslhangindent}
  \fi
  \setlength{\itemsep}{#2\baselineskip}}}
 {\end{list}}
\usepackage{calc}

\providecommand{\tightlist}{%
  \setlength{\itemsep}{0pt}\setlength{\parskip}{0pt}}

\makeatletter
\@ifpackageloaded{caption}{}{\usepackage{caption}}
\AtBeginDocument{%
\ifdefined\contentsname
  \renewcommand*\contentsname{Table of contents}
\else
  \newcommand\contentsname{Table of contents}
\fi
\ifdefined\listfigurename
  \renewcommand*\listfigurename{List of Figures}
\else
  \newcommand\listfigurename{List of Figures}
\fi
\ifdefined\listtablename
  \renewcommand*\listtablename{List of Tables}
\else
  \newcommand\listtablename{List of Tables}
\fi
\ifdefined\figurename
  \renewcommand*\figurename{Figure}
\else
  \newcommand\figurename{Figure}
\fi
\ifdefined\tablename
  \renewcommand*\tablename{Table}
\else
  \newcommand\tablename{Table}
\fi
}
\@ifpackageloaded{float}{}{\usepackage{float}}
\floatstyle{ruled}
\@ifundefined{c@chapter}{\newfloat{codelisting}{h}{lop}}{\newfloat{codelisting}{h}{lop}[chapter]}
\floatname{codelisting}{Listing}

\usepackage{amsthm}
\theoremstyle{plain}
\newtheorem{theorem}{Theorem}[section]
\theoremstyle{remark}
\AtBeginDocument{}

\makeatother
\makeatletter
\@ifpackageloaded{caption}{}{\usepackage{caption}}
\@ifpackageloaded{subcaption}{}{\usepackage{subcaption}}
\makeatother
\usepackage{bookmark}
\IfFileExists{xurl.sty}{\usepackage{xurl}}{} 
\hypersetup{
  pdftitle={A Base-Anchored Representation of Fitted Loss Models},
  pdfauthor={Ariel Balter},
  colorlinks=true,
  linkcolor={blue},
  filecolor={Maroon},
  citecolor={Blue},
  urlcolor={Blue},
  pdfcreator={LaTeX via pandoc}}

\title{A Base-Anchored Representation of Fitted Loss Models}
\usepackage{etoolbox}
\makeatletter
\providecommand{\subtitle}[1]{
  \apptocmd{\@title}{\par {\large #1 \par}}{}{}
}
\makeatother
\subtitle{Rating Tables from Any Model}
\author{Ariel Balter}
\date{December 11, 2026}
\begin{document}
\maketitle
\begin{abstract}
Modern loss models produce predictions through increasingly diverse
fitting methods and internal representations. But a useful actuarial
interpretation requires consistent definitions of baseline risk,
individual rating effects, and interactions. A model's own terms do not,
in general, supply these, because different allocations among main
effects and interactions (i.e.~different coding schemes) can give
identical predictions. We show that when a model is combined with a
chosen base level, the anchored functional decomposition provides an
exact and unique set of rate relativities, each of which depends only on
its own variables, is neutral whenever any of them is at base, and
requires no reference portfolio. We suggest that the resulting
relativity functions provide common objects for inspecting and comparing
fitted models across model families. Relativities read directly from GLM
coefficients in which the fitted model already satisfies the base
conditions are a special case. In general, the base-anchored functions
evaluated for a given policy are the actual rate relativities, which
supports their use in existing rating plans and regulatory review. We
give a constructive derivation and discuss the limits imposed by
interaction order and model support.
\end{abstract}

\section{Introduction}\label{introduction}

\begin{quote}
``The public wants two things from insurance regulators. They want
solvent insurers who are financially able to make good on the promises
they have made and they want insurers to treat policyholders and
claimants fairly.'' (National Association of Insurance Commissioners
2011)
\end{quote}

Insurance is a bet on risk. To know how much to bet on an unknown risk,
it's natural to compare how risky it is to a known risk. Underwriters
and actuaries calculate the risk or cost of a policy by comparing it to
an established base level. This has led to the concept of rating tables
composed of ``risk relativities,'' which are so fundamental to the
industry that they are regulated and must be filed with the state.

Even as insurance modelers and regulators embrace recent advances in
modeling frameworks, rating plans are still filed as a base rate with
tables of rating factors (Werner and Modlin 2010; California Department
of Insurance 2026), and for GLMs the NAIC asks regulators to compare
model-indicated, current, and selected relativities for each rating
characteristic (National Association of Insurance Commissioners 2025,
item C.3.a, p.~43). Its appendices for regularized GLMs and GAMs repeat
that item unchanged (2025, 85, 110). The appendix for tree-based models
does not. It asks instead for support connecting the model's indicated
values to the selected rates (2025, 134), and for partial dependence,
accumulated local effects, or Shapley plots for every variable (2025,
151). Those measures average over a portfolio, so they describe the
model and the book together. The per-variable relativity that regulators
review for every other model family has no agreed counterpart for trees.
This paper supplies one, together with the interaction tables needed to
make it exact.

In contrast, relativity functions derived from the anchored functional
decomposition of Kuo et al. (2010) are uniquely defined and have a
number of valuable properties (Table~\ref{tbl-contributions}). As a
result, we propose using them as a canonical, transparent, and
comparable way to represent loss models and create rating plans.

\begin{longtable}[]{@{}
  >{\raggedright\arraybackslash}p{(\linewidth - 2\tabcolsep) * \real{0.5000}}
  >{\raggedright\arraybackslash}p{(\linewidth - 2\tabcolsep) * \real{0.5000}}@{}}
\caption{Properties of the base-anchored
representation.}\label{tbl-contributions}\tabularnewline
\toprule\noalign{}
\begin{minipage}[b]{\linewidth}\raggedright
Contribution
\end{minipage} & \begin{minipage}[b]{\linewidth}\raggedright
Practical value
\end{minipage} \\
\midrule\noalign{}
\endfirsthead
\toprule\noalign{}
\begin{minipage}[b]{\linewidth}\raggedright
Contribution
\end{minipage} & \begin{minipage}[b]{\linewidth}\raggedright
Practical value
\end{minipage} \\
\midrule\noalign{}
\endhead
\bottomrule\noalign{}
\endlastfoot
\textbf{Unique allocation under specified base conditions} & Main
effects and interactions have defined meanings, rather than meanings
inherited from a fitting package's parameterization. \\
\textbf{Exact reproduction of predictions} & The representation
preserves the fitted model's rates when all required components are
retained. \\
\textbf{Applicability across model families} & GLMs, GAMs, trees, and
pooled or regularized models can be inspected through the same
mathematical objects. \\
\textbf{Independence from a reference portfolio after fitting} & Holding
the fitted function and base cell fixed, changing the portfolio used for
inspection does not change the decomposition. \\
\end{longtable}

\section{What Makes a Rating Plan}\label{sec-rating-plan}

The traditional way of calculating relativities was directly from data
on past losses. The one-way relativity for variable \(i\) at value
\(v\), in a book of records \(k = 1, \dots, n\) with observed loss cost
\(\ell_k\) and exposure \(e_k\), is

\[
R_i(v) \;=\; \frac{\bar{\ell}_i(v)}{\bar{\ell}}
\;=\; \frac{\displaystyle\sum_{k:\, x_{ik} = v} e_k\, \ell_k \Big/ \sum_{k:\, x_{ik} = v} e_k}{\displaystyle\sum_{k} e_k\,\ell_k \Big/ \sum_{k} e_k},
\]

the exposure-weighted average loss cost among records with \(x_i = v\),
divided by the same average over the whole book. Relative to a base
level \(b\) instead of the book average, use
\(\bar{\ell}_i(v) / \bar{\ell}_i(b)\).

It was always understood that one-way relativities are confounded by
relationships between variables, i.e.~the relativity for one variable
depends on how the other variables happen to be distributed in the book.
Calculating multi-way relativities can eliminate confounding, but
generates more noise due to thin cells: the number of cells grows as the
product of the numbers of levels, while the amount of data stays the
same, so most cells hold too few claims to give a credible average.

A table-based rating plan consists of a set of tables (with a rating
factor being simply a one-dimensional table), each of which represents
the risk relative to a base level for an individual segment of the risk
variables. The total risk for a policy is determined by multiplying the
risk from each segment as indexed by the values of the risk variables in
that policy.

The product must also include a base rate \(r_0\), applying to a base
cell \(\mathbf{b} = (b_1, \dots, b_p)\) that we choose on principles we
decide. It often makes sense to choose a base value that is highly
representative of the book as a whole, so that the base cell is as close
to being a ``typical'' policy as possible. Alternatively, a variable may
have a natural 0 point. The base rate is the model's prediction at the
base cell, up to an overall level adjustment:

\[ r_0 = \mu(\mathbf{b}) \times (\text{level adjustment}). \]

The level adjustment is set by the overall rate indication and absorbs
the off-balance; the tables are unaffected by it, so we drop it from
here on.

The plan then needs tables for variables and for combinations of
variables, so that for any policy with cell
\(\mathbf{x} = (x_1, \dots, x_p)\), the total rate relativity is found
by

\[
R(\mathbf{x}) \;=\; r_0 \times \prod_i r_i(x_i) \times \prod_{i<j} r_{ij}(x_i, x_j) \times \prod_{i<j<k} r_{ijk}(x_i, x_j, x_k) \times \cdots = \mu(\mathbf{b}) \times \prod_{S \neq \emptyset} r_S(\mathbf{x}_S)
\]

Here, \(r_0 = \mu(\mathbf{b})\) is the base rate, and \(r_S\) is the
\(|S|\)-way rating table for the variable set \(S\): a table with
\(|S|\) columns giving the levels of the variables in \(S\) and one
column giving the rating factor, one row per cell \(\mathbf{x}_S\). A
rating factor, also known as a \emph{rate relativity} is one entry
\(r_S(\mathbf{x}_S)\). The plan is the base rate together with all the
tables. Rating a policy means finding, in each table, the one row that
matches the policy's values of that table's variables, and multiplying
those factors into the base rate.

Actuarial criteria for rating relativities have long emphasized the
concepts of balance, credibility, and agreement with observed experience
(Bailey and Simon 1960). Broader principles of risk classification
likewise address homogeneity, credibility, and predictive stability
(American Academy of Actuaries 1980). When a rating plan is derived from
a statistical loss model, these statistical criteria guide the
development and validation of that model: the selection of risk
variables, the estimation of cost differences, the treatment of limited
data, and the assessment of predictive performance. They concern how
well \emph{the loss model represents the underlying risk}, which has
been addressed in many recent books and manuscripts (Goldburd et al.
2025; Anderson et al. 2007; Werner and Modlin 2010; Chalk et al. 2026).

If all we cared about was the model output, knowing how to create rating
tables from model coefficients would not matter. We would just plug a
policy into the model and calculate the relative risk. However, this
``black box'' approach does not satisfy the \emph{explainability}
requirements our insurance regulations impose. Regulating insurance
pricing means being able to see inside rating models and observe how
they work.

That said, the requirements previously discussed really constrain the
model itself. The model and modeler bear the responsibility for ensuring
balance, credibility, reliability, and the other concerns. Using
functional decomposition, we can separate those concerns from the
process of turning the model into a rating plan. A plan that reproduces
every model prediction has the same prediction errors and the same class
and aggregate balance on the same experience. It preserves the model's
empirical strengths and limitations. Empirical adequacy, however, does
not specify how predictions should be allocated among tables or how an
individual entry should be interpreted.

Therefore, we take having an appropriate fitted model as given and state
five requirements we believe characterize a successful and fileable
rating plan:

\begin{enumerate}
\def\labelenumi{\arabic{enumi}.}
\tightlist
\item
  \textbf{Fidelity.} The rating plan recapitulates the model
\item
  \textbf{Locality.} The tables can be inspected individually and don't
  mix information.
\item
  \textbf{Base neutrality.} Variables at the base level do not affect
  the rate.
\item
  \textbf{Transparency.} The path from the model to the rating plan is
  clear.
\item
  \textbf{Mix Independence.} The rating plan depends only on the data
  generating process, not a particular book.
\end{enumerate}

We will show that requirements 1-3 are necessary and sufficient for the
base-anchored decomposition and that requirements 4 and 5 follow
naturally.

\section{Rating Plans from Models}\label{rating-plans-from-models}

A table-based rating plan expresses a policy's rate as a base rate
multiplied by factors selected from tables. Each table is indexed by one
or more rating variables. A fitted loss model, in contrast, supplies a
prediction for a policy without necessarily supplying that table
structure. This paper asks how to pass from the prediction function to a
set of rating tables without changing its predictions.

GLM references give familiar examples of this process. With a log link
and reference-level coding, exponentiated categorical coefficients
become rating factors, and the exponentiated intercept gives the
prediction at the base case. Anderson et al. (2007, paras. 1.122--1.130)
and Goldburd et al. (2025, secs. 2.4.2--2.4.3) explain this
construction. They also discuss interactions and the interpretation of
effects relative to a base. The question here is how to state the
conditions behind that construction and apply them to a fitted
prediction function in general.

The convenience of this familiar case can obscure a distinction between
a fitted model term and a rating table. While they coincide in
base-aligned coding, they will not when a different coding,
transformation, or centering convention is used. A spline or GAM term,
for example, need not be zero at the intended rating base.
Regularization does not itself destroy the correspondence when the term
structure retains that property. But partial-pooling creates the level
coding as part of the fitting process, and therefore cannot be specified
in advance.

It would be advantageous if we had a universal method to create
comparable rating plans from fitted models without requiring the model
definition to coincide with the rating plan, as it just happens to for
some GLMs. The difficulty is not simply the absence of convenient
coefficients. Even a model written as main effects plus interactions can
admit different allocations of the same prediction among those terms.
Lengerich et al. (2020) examine the consequences of this
\emph{identifiability} problem. For rating tables, the allocation is
especially important because each table is expected to represent a
particular adjustment relative to specified base levels.

The base-anchored decomposition we describe gives the desired tool.
Given a loss model and an established base level, there is a unique set
of tables that fulfills a set of reasonable and mathematically defined
requirements for a rating plan. We present it as a special case of the
anchored decomposition of Kuo et al. (2010), who give a general
treatment that includes both anchored and averaged ANOVA decompositions
and their uniqueness.

\subsection{Key Result}\label{key-result}

Let \(\mu(\mathbf{x})>0\) be a fitted expected loss-cost function of
\(p\) rating variables \(\mathbf{x}=(x_1,\ldots,x_p)\), and let
\([p]=\{1,\ldots,p\}\) index those variables. For a multiplicative plan,
set \(y=\log\mu\). The same construction applies directly to a
real-valued prediction function \(y\) for an additive plan.

\[
y(\mathbf{x}) = f_0 + \sum_i f_i(x_i) + \sum_{i<j} f_{ij}(x_i, x_j) + \sum_{i<j<k} f_{ijk}(x_i, x_j, x_k) + \cdots = \sum_{T \in \mathcal{T}} f_T(\mathbf{x}_T),
\]

where each sum includes only the terms the model actually contains.
Lowercase letters \(i, j\) denote single variables, \(i \in [p]\), and
\(\mathcal T\subseteq 2^{[p]}\) is the collection of index sets
appearing in the model's representation. Thus, each \(T\in\mathcal T\)
specifies the variables on which the term \(f_T\) may depend, and the
constant is written as \(f_\emptyset = f_0\).

Capital letters \(R\), \(S\), \(T\) denote sets of variables,
\(S \subseteq [p]\), and the empty set is allowed. For any set of
variables \(S\), \(\mathbf{x}_S=(x_i)_{i\in S}\) denotes the values of
the variables in \(S\). Let \(\mathbf{b}=(b_1,\ldots,b_p)\) be the
chosen base cell. For a set of variables \(R\), write
\(y(\mathbf{x}_R,\mathbf{b}_{-R})\) for the model evaluated with the
variables in \(R\) at their policy values and every other variable at
base.

Suppose that there exists a set of functions \(g_S\) that meet
requirements 1-3, i.e.

\begin{enumerate}
\def\labelenumi{\arabic{enumi}.}
\item
  Fidelity: \begin{equation}\phantomsection\label{eq-model-from-g}{
   y(\mathbf{x}) = \sum_{T \in \mathcal{T}} f_T(\mathbf{x}_T) = \sum_{S \subseteq [p]} g_S(\mathbf{x}_S),
   }\end{equation}

  where \(g_\emptyset = g_0 = y(\mathbf{b})\) is the log base rate and
\item
  Locality: \[
   g_S(\mathbf{x}) = g_S(\mathbf{x}') \quad \text{whenever } \mathbf{x}_S = \mathbf{x}'_S .
   \]
\item
  Base neutrality

  \[
   g_S(\mathbf{x}_S) = 0 \quad \text{whenever } x_i = b_i \text{ for any } i \in S.
   \]
\end{enumerate}

then this representation is unique, and the functions \(g_S\), which are
log rate relativities, can be calculated from the model as follows:

\begin{equation}\phantomsection\label{eq-key}{
g_S(\mathbf{x}_S) = \sum_{R \subseteq S} (-1)^{|S| - |R|}\, y(x_R, b_{-R}) = \sum_{T \in \mathcal{T},\; T \supseteq S} \; \sum_{R \subseteq S} (-1)^{|S| - |R|}\, f_T(x_R, b_{T \smallsetminus R}).
}\end{equation}

Because the functions \(g_S\) can be expressed in terms of the model
terms \(f_T\), the representation meets the requirements of
transparency. And because constructing the functions \(g_S\) requires
only the model output or its terms, they are implicitly mix-independent.

Because this representation is unique, it offers the possibility of
being a canonical representation of loss functions, as well as meeting
all of the requirements of a set of rating tables.

In \hyperref[sec-appendix-a]{Appendix A} we introduce operators that
allow us to represent the formula simply as
\(g_S = \mathbb{B}_{-S}\Delta_S\, y\) and prove the result in general
(Theorem~\ref{thm-anchored}), for any function, in just a few lines.

Readers familiar with functional ANOVA or explainable machine learning
will recognize the structure of Equation~\ref{eq-key}: an
inclusion--exclusion (Möbius inversion) over subsets of variables. What
distinguishes decompositions of this kind is how the variables outside
the subset are treated. In the functional ANOVA decomposition, in
partial dependence, and in Shapley values as usually computed, they are
averaged over a population. The closest relative is the decomposition of
Hiabu, Meyer, and Wright (2023, Theorem 2.2), which has the form of
Equation~\ref{eq-key} with each base-cell evaluation
\(y(\mathbf{x}_R, \mathbf{b}_{-R})\) replaced by an average of \(y\)
over the marginal distribution of the variables outside \(R\). Its main
effects are partial dependence functions less the intercept, and
interventional SHAP values are weighted sums of its components. Bordt
and von Luxburg (2023) show that every such decomposition is the Möbius
transform of a value function. Here the variables outside the subset are
set to the base cell instead. This is the \emph{anchored decomposition}
of numerical analysis (Sobol' 1969; Kuo et al. 2010), and its value
function is the baseline one of Sundararajan and Najmi (2020). That one
change is why the tables depend only on the model and the base cell, and
not on the book.

\subsection{Implication for Rating
Factors}\label{implication-for-rating-factors}

The fact that this decomposition exists and is unique implies an
important principle for rating tables. Assuming that a sufficiently
accurate loss model has been created,

\begin{quote}
Whatever the fitted model is---GLM, GAM, GBM, or tree ensemble---the
recipe produces a (putatively) fileable set of tables that reproduce it
exactly at every cell.
\end{quote}

We aren't claiming that a state regulator would view a 6-way interaction
table derived from a GBM as fileable. So, in practice, this requires a
declared and bounded interaction structure (which variables may
interact, up to what order). This structure keeps the number and order
of the tables manageable and tells us which of the \(2^p - 1\) possible
tables are nonzero. However, the recipe only guarantees that the tables
match the model. It's still up to the modeler to make sure the model
matches the losses.

\section{Rating Plan Requirements}\label{sec-requirements}

\subsection{Fidelity}\label{fidelity}

The fidelity requirement states that the plan reproduces the model for
every policy cell, as in Equation~\ref{eq-model-from-g}:

\[
y(\mathbf{x}) = \sum_{T \in \mathcal{T}} f_T(\mathbf{x}_T) = \sum_{S \subseteq [p]} g_S(\mathbf{x}_S).
\]

We are entrusting the model to account for credibility, accuracy, and
balance and require the rating plan to faithfully recapitulate the
model, and therefore should assign the same risk relativities to
policies as the model does and have the same class balance. A rating
plan that reproduces the model's predictions exactly necessarily
preserves its class and aggregate balance and its prediction errors on
the same experience. The decomposition representation therefore inherits
the model's empirical strengths and limitations.

\subsection{Locality}\label{locality}

The locality requirement demands that the tables can operate
individually and don't mix information.

A table indexed by \(S\) depends only on \(\mathbf{x}_S\). Its entry can
be selected without consulting policy variables outside \(S\), the
values of other tables, or an accumulated rate. A variable may occur in
several tables because it may participate in several interactions. A
rating plan built on a product (or sum) of rating tables accumulates in
isolated increments that can be individually examined and critiqued.
Each table is looked up by its own variables alone, and the tables
combine in any order to give the rate.

Hiabu, Meyer, and Wright (2023) call this property \emph{global}, and
reserve \emph{local} for explanations, such as SHAP values, that depend
on the whole observation.

\subsection{Base Neutrality}\label{base-neutrality}

Base neutrality requires that every nonconstant table is neutral
whenever any of its indexed variables is at base:

\[
g_S(\mathbf{x}_S)=0
\quad\text{if }x_i=b_i\text{ for some }i\in S.
\]

A table indexed by a set of variables \(S\) is intended to measure the
effect of moving every variable in \(S\) away from the baseline to a
target value. If any of them remains at baseline, this movement has not
occurred, so the incremental effect represented by \(r_S\) must vanish.
\(g_S = 0\) (\(r_S = 1\)) whenever any variable in \(S\) is at its base
level. On the multiplicative scale, the neutral value is \(r_S=1\). For
a two-way table this condition applies to the whole base row and base
column, not only their intersection.

\subsection{Transparency}\label{transparency}

The transparency requirement ensures that we can see the model through
the rating plan.

Equation~\ref{eq-model-from-g} shows that we can express the model
completely in terms of the tables \(g_S\), and that those functions
depend only on the model variables and the established base level. Each
entry has an explicit, reproducible interpretation in terms of the
model's predictions and those base levels. A reviewer can examine how
the entry was obtained and how it contributes to the final rate. This is
a practical objective of the representation, not a claim that an
arbitrary underlying model becomes easy to explain. In practice,
regulators are mostly concerned about preventing rates from being
excessive, inadequate, or unfairly discriminatory. Transparency requires
that every number in the rating plan can be traced to specific terms,
characteristics, or predictions of the model. Stated mathematically:

The rate tables \(r_S(\mathbf{x}_S)\) are functions \emph{only} of the
model variables \((x_1, x_2, \dots, x_p)\) and model terms \(f_T\).

\subsection{Mix Independence}\label{mix-independence}

Mix independence means that the plan is based on a model, not a
particular experience.

Equation~\ref{eq-key} shows how \(g_S\) can be derived from model
predictions (the sum on \(y\)) but also directly from the model
\emph{terms} (think coefficients in a GLM), which have been tuned using
the empirical data, but now represent a particular DGP. Where Bailey and
Simon (1960), Chalk et al. (2026), and others talk about reliability or
predictive stability, we think the most rigorous way to address this
concern is by talking about mix independence. The loss model underlying
a rating plan gives us the distribution for the loss, \(y\), conditioned
on the rating variables, \(x_i\): \(P(Y | \mathbf{X})\). The joint
distribution of losses and rating variables,
\(P(Y,\mathbf{X}) = P(Y|\mathbf{X})P(\mathbf{X})\), requires knowing the
prior distribution \(P(\mathbf{X})\), i.e.~the mix. A rating table that
is ``reliable'' should depend only on \(P(Y|\mathbf{X})\) and not
\(P(Y,\mathbf{X})\).

We assume that losses are driven by some data generating process (DGP)
that depends on the characteristics of the insured entity and
policyholder---say the combination of (house, owner, location) or (car,
driver). If the marketing department begins targeting different customer
bases, the mix, i.e.~\(P(\mathbf{X})\) would change, but the DGP,
i.e.~\(P(Y|\mathbf{X})\)---the risk due to a particular person driving a
particular car, or a particular house constructed a particular way
standing in a particular climate---would not.

Although we may \emph{fit} our model using empirical data, to ensure our
rating tables are mix-independent, we must require that they can be
calculated without any reference to the empirical experience or book on
which the model was tuned. In other words, we want the rating plan to
depend only on the data generating process (DGP), not the book. This
fundamentally excludes empirical rate relativities, but also excludes
many explainable ML concepts. Functional ANOVA, (standard) Shapley
values, and partial relativities are all calculated by averaging over a
particular mix. An individual conditional expectation (ICE) curve
(Goldstein et al. 2015) is not averaged; the one-way base-anchored table
is the centered ICE curve of the base cell. Empirical relativities
(Section~\ref{sec-rating-plan}) \(R_i(v) = \bar{y}_i(v)/\bar{y}\) are
implicitly tied to the book mix. But, even if traditional relativities
are calculated from the model output rather than empirically, they can
still pick up mix effects due to averaging.

\section{Connection to fitted model terms}\label{sec-terms}

The construction uses predictions and does not require a model to expose
its internal terms. This makes it applicable to so-called ``black box''
models. When the chosen additive-scale function does have a
representation

\[
y(\mathbf{x})=\sum_{T\in\mathcal{T}}f_T(\mathbf{x}_T),
\]

where the constant is indexed by \(T=\emptyset\), the tables can also be
written as

\begin{equation}\phantomsection\label{eq-termwise}{
g_S(\mathbf{x}_S)
=
\sum_{\substack{T\in\mathcal{T}\\T\supseteq S}}
\sum_{R\subseteq S}(-1)^{|S|-|R|}
f_T(\mathbf{x}_R,\mathbf{b}_{T\setminus R}).
}\end{equation}

Every model term containing \(S\) can contribute to its table. Terms not
containing \(S\) cancel under differencing. Consequently, a table can be
nonzero only if its variable set is contained in some model term. The
result is an upper bound on which tables are needed; cancellations can
make additional tables zero. Hiabu, Meyer, and Wright (2023, Corollary
2.4) give the same term-wise form for their averaged decomposition and
use it to compute the decomposition of a tree ensemble one tree at a
time.

For example, if

\[
y=f_0+f_1(x_1)+f_2(x_2)+f_{12}(x_1,x_2),
\]

then

\begin{equation}\phantomsection\label{eq-term-example}{
\begin{aligned}
g_0&=f_0+f_1(b_1)+f_2(b_2)+f_{12}(b_1,b_2),\\
g_1(x_1)&=f_1(x_1)-f_1(b_1)
             +f_{12}(x_1,b_2)-f_{12}(b_1,b_2),\\
g_2(x_2)&=f_2(x_2)-f_2(b_2)
             +f_{12}(b_1,x_2)-f_{12}(b_1,b_2),\\
g_{12}(x_1,x_2)&=f_{12}(x_1,x_2)-f_{12}(x_1,b_2)\\
&\qquad-f_{12}(b_1,x_2)+f_{12}(b_1,b_2).
\end{aligned}
}\end{equation}

The one-way table includes any variation in \(f_{12}\) that remains when
the other variable is at base. The interaction table contains the
remainder after those baseline effects have been removed. Thus, a fitted
model term and a rating table need not be the same function.

It's worthwhile understanding why we need two sums in the term-wise
form. The outer sum runs over every model term \(f_T\) that contains all
of the variables in \(S\), because any of those terms could be
contributing (leaking) information that belongs in the table \(g_S\).
The inner sum works on one particular term \(f_T\): it runs over every
subset \(R\) of \(S\), setting the variables in \(R\) to their actual
values \(x_R\) and the remaining variables in \(T\) to their base
values, and applies the sign \((-1)^{|S| - |R|}\). The variables in
\(T\) that are not in \(S\) stay at base throughout.

\section{GLM tables as a special case}\label{sec-glm}

The familiar practice of reading rating factors from GLM coefficients is
the special case of Equation~\ref{eq-key} in which the fitted terms
already satisfy the base conditions. We derive the tables for an
arbitrary coding and then specialize.

\subsection{A GLM under any coding}\label{a-glm-under-any-coding}

Under whatever coding the model uses, we can write the design-matrix
columns belonging to variable \(i\) as \(z_{i,k}(x_i)\), \(k \in K_i\).
A categorical variable may contribute several columns, depending on its
coding, while a numeric variable entering linearly contributes one.

\begin{equation}\phantomsection\label{eq-general-glm}{
y(\mathbf{x}) = \beta_0 + \sum_{\substack{T \in \mathcal{T} \\ T \neq \emptyset}} \; \sum_{\mathbf{k} \in K_T} \beta_{T,\mathbf{k}} \prod_{i \in T} z_{i,k_i}(x_i),
\qquad K_T = \prod_{i \in T} K_i .
}\end{equation}

Here \(\mathbf{k} = (k_i)_{i \in T}\) selects one column for each
variable in \(T\), so \(\beta_{T,\mathbf{k}}\) is the coefficient of one
product of columns. For a main effect, \(\mathbf{k}\) is a single column
index. A product the model omits has coefficient zero. The constant is
\(f_\emptyset = \beta_0\), and a single nonconstant term is

\begin{equation}\phantomsection\label{eq-glm-term}{
f_T(\mathbf{x}_T) = \sum_{\mathbf{k} \in K_T} \beta_{T,\mathbf{k}} \prod_{i \in T} z_{i,k_i}(x_i) .
}\end{equation}

\subsection{Coded base values}\label{coded-base-values}

Let \(c_{i,k} = z_{i,k}(b_i)\) be the \emph{coded base value} of column
\(k\) of variable \(i\), i.e.~the value that column takes when \(x_i\)
is at its base level. It is a number determined by the coding, and
should not be confused with the base level \(b_i\) itself. Setting the
variables of \(T\) outside \(R \subseteq T\) to base gives

\begin{equation}\phantomsection\label{eq-glm-base}{
f_T(\mathbf{x}_R, \mathbf{b}_{T \smallsetminus R}) = \sum_{\mathbf{k} \in K_T} \beta_{T,\mathbf{k}} \prod_{i \in R} z_{i,k_i}(x_i) \prod_{j \in T \smallsetminus R} c_{j,k_j} .
}\end{equation}

Substituting into Equation~\ref{eq-key} gives, for nonempty \(S\),

\begin{equation}\phantomsection\label{eq-glm-g}{
g_S(\mathbf{x}_S) = \sum_{\substack{T \in \mathcal{T} \\ T \supseteq S}} \; \sum_{R \subseteq S} (-1)^{|S| - |R|} \sum_{\mathbf{k} \in K_T} \beta_{T,\mathbf{k}} \prod_{i \in R} z_{i,k_i}(x_i) \prod_{j \in T \smallsetminus R} c_{j,k_j} .
}\end{equation}

Every piece of this sum has \(R \subseteq S \subseteq T\): the first
inclusion comes from the inner sum and the second from the outer sum.
The constant is the model evaluated at the base cell,

\begin{equation}\phantomsection\label{eq-glm-g0}{
g_\emptyset = y(\mathbf{b}) = \beta_0 + \sum_{\substack{T \in \mathcal{T} \\ T \neq \emptyset}} \; \sum_{\mathbf{k} \in K_T} \beta_{T,\mathbf{k}} \prod_{j \in T} c_{j,k_j} .
}\end{equation}

These two expressions hold for any coding. In general, the table for
\(S\) can collect contributions from every model term that contains
\(S\), and the log base rate need not equal the intercept.

\subsection{When the coded base values are
zero}\label{when-the-coded-base-values-are-zero}

Now suppose every coded base value is zero, \(c_{i,k} = 0\). In
Equation~\ref{eq-glm-g} the last product vanishes unless
\(T \smallsetminus R\) is empty, that is, unless \(T \subseteq R\).
Together with \(R \subseteq S \subseteq T\) this forces \(R = S = T\).
The one surviving piece has sign \(+1\) and contains no base values, so

\begin{equation}\phantomsection\label{eq-glm-result}{
g_S(\mathbf{x}_S) = f_S(\mathbf{x}_S) = \sum_{\mathbf{k} \in K_S} \beta_{S,\mathbf{k}} \prod_{i \in S} z_{i,k_i}(x_i)
}\end{equation}

for every nonempty \(S \in \mathcal{T}\). If \(S \notin \mathcal{T}\),
no \(T\) equals \(S\), and \(g_S = 0\). In Equation~\ref{eq-glm-g0}
every product vanishes, so \(g_\emptyset = \beta_0\): the intercept is
the log base rate.

The condition is also necessary, in the following sense. Suppose every
variable has a main effect, and ask that \(g_S = f_S\) hold for every
choice of coefficients. Setting every coefficient except those of the
main effect of variable \(i\) to zero gives
\(g_i(x_i) = f_i(x_i) - f_i(b_i) = f_i(x_i) - \sum_{k \in K_i} \beta_{i,k}\, c_{i,k}\),
which equals \(f_i(x_i)\) for every choice of the \(\beta_{i,k}\) only
if each \(c_{i,k} = 0\). Thus a coding guarantees that the fitted terms
equal the tables for every choice of coefficients exactly when every
coded base value is zero. A particular fitted model can satisfy the
identity without this, when nonzero coded base values happen to cancel.

\subsection{Which codings qualify}\label{which-codings-qualify}

Table~\ref{tbl-codings} lists the coded base values of common codings.

\begin{longtable}[]{@{}
  >{\raggedright\arraybackslash}p{(\linewidth - 4\tabcolsep) * \real{0.3333}}
  >{\raggedright\arraybackslash}p{(\linewidth - 4\tabcolsep) * \real{0.3333}}
  >{\raggedright\arraybackslash}p{(\linewidth - 4\tabcolsep) * \real{0.3333}}@{}}
\caption{Coded base values under common
codings.}\label{tbl-codings}\tabularnewline
\toprule\noalign{}
\begin{minipage}[b]{\linewidth}\raggedright
Coding
\end{minipage} & \begin{minipage}[b]{\linewidth}\raggedright
Columns
\end{minipage} & \begin{minipage}[b]{\linewidth}\raggedright
Coded base value
\end{minipage} \\
\midrule\noalign{}
\endfirsthead
\toprule\noalign{}
\begin{minipage}[b]{\linewidth}\raggedright
Coding
\end{minipage} & \begin{minipage}[b]{\linewidth}\raggedright
Columns
\end{minipage} & \begin{minipage}[b]{\linewidth}\raggedright
Coded base value
\end{minipage} \\
\midrule\noalign{}
\endhead
\bottomrule\noalign{}
\endlastfoot
Treatment, reference level at base & \(z_{i,k} = \mathbf{1}[x_i = k]\),
one per non-base level & \(0\) \\
Treatment, reference level elsewhere &
\(z_{i,k} = \mathbf{1}[x_i = k]\), one per non-reference level & \(1\)
for the base level's own column, \(0\) for the others \\
Sum (deviation), base at the omitted level & the base level's row is all
\(-1\) & \(-1\) \\
Numeric, measured from base & \(z_i = x_i - b_i\) & \(0\) \\
Numeric, raw & \(z_i = x_i\) & \(b_i\) \\
\end{longtable}

Two statements should be kept apart, and the notation of
Equation~\ref{eq-glm-term} shows the difference. When the coded base
values are zero, a table entry is the fitted term evaluated at a cell,

\[
g_S(\mathbf{x}_S) = \sum_{\mathbf{k} \in K_S} \beta_{S,\mathbf{k}} \prod_{i \in S} z_{i,k_i}(x_i),
\]

which is in general a sum of several coefficients, each weighted by the
values its columns take at that cell.

\emph{The fitted terms are the tables} whenever every coded base value
is zero. Nothing else is required of the columns. This includes
treatment coding at base, numeric variables measured from base, and any
other basis whose functions vanish at base.

\emph{A single coefficient is a table entry} under a stronger condition:
the columns are indicators, so that at each off-base cell exactly one
product of columns equals one and every other product is zero. The sum
then collapses to one coefficient. This is treatment coding with the
reference level at base.

An ordered factor with three levels shows the first without the second.
Code it so that column \(k\) equals one for every level above level
\(k\):

\begin{longtable}[]{@{}llll@{}}
\caption{A coding with zero coded base values whose coefficients are not
all table entries.}\label{tbl-step-coding}\tabularnewline
\toprule\noalign{}
Level & \(z_{i,1}\) & \(z_{i,2}\) & Table entry \(g_i\) \\
\midrule\noalign{}
\endfirsthead
\toprule\noalign{}
Level & \(z_{i,1}\) & \(z_{i,2}\) & Table entry \(g_i\) \\
\midrule\noalign{}
\endhead
\bottomrule\noalign{}
\endlastfoot
1 (base) & \(0\) & \(0\) & \(0\) \\
2 & \(1\) & \(0\) & \(\beta_{i,1}\) \\
3 & \(1\) & \(1\) & \(\beta_{i,1} + \beta_{i,2}\) \\
\end{longtable}

The base row is zero, so the fitted term is the table. But
\(\beta_{i,2}\) is the step from level 2 to level 3, and the entry for
level 3 is the sum of two coefficients. A numeric variable measured from
its base is another case: \(g_i(x_i) = \beta_i\,(x_i - b_i)\) is the
table, and \(\beta_i\) is a slope that parameterizes a factor function.

Under treatment coding with the reference level at base, both statements
hold. \(K_i\) is the set of non-base levels, and exactly one product of
indicators in Equation~\ref{eq-glm-term} equals one for a policy with
every variable in \(T\) off base. The term then reduces to a single
coefficient: \(g_i(\ell) = \beta_{i,\ell}\) for a main effect and
\(g_{ij}(\ell, m) = \beta_{ij,(\ell,m)}\) for a two-way interaction. For
a log-link model the corresponding factors are \(r_S = \exp(g_S)\), so
each exponentiated coefficient is a table entry and \(\exp(\beta_0)\) is
the base rate.

This is why the custom of reading rating factors from the coefficients
of a treatment-coded GLM works.

The treatment-coded case reproduces specific constructions in the
actuarial references. Anderson et al. (2007, paras. 1.127--1.130 and
2.80--2.83) use omitted reference levels and neutral base rows and
columns. Goldburd et al. (2025, secs. 2.4.2, 5.6) explain exponentiated
categorical coefficients and additional interaction effects. Holmes and
Casotto (2025, sec. 1.5) give a direct coefficient-to-table example.
Each is an instance of zero coded base values.

\section{Worked example}\label{sec-example}

We illustrate the construction on \texttt{freMTPL2freq}, a public
dataset of 677,991 French motor third-party liability policies (Dutang
and Charpentier 2024; Noll, Salzmann, and Wüthrich 2020). The full
analysis, with code, is in the supplementary material (Balter 2026).

\subsection{Model and base cell}\label{model-and-base-cell}

We fit one Poisson GAM for claim frequency, with a log link and an
exposure offset (Wood 2011):

\begin{itemize}
\tightlist
\item
  a smooth of driver age for each fuel type, with a fuel main effect;
\item
  smooths of vehicle age and bonus-malus;
\item
  area as a treatment-coded factor;
\item
  region as a partially pooled (random) effect.
\end{itemize}

In the notation of Section~\ref{sec-terms}, the model's terms are

\[
\begin{aligned}
\mathcal{T} = \bigl\{&\emptyset,\ \{\text{DrivAge}, \text{VehGas}\},\ \{\text{VehGas}\},\ \{\text{VehAge}\},\\
&\{\text{BonusMalus}\},\ \{\text{Area}\},\ \{\text{Region}\}\bigr\}.
\end{aligned}
\]

There is no term on driver age alone. The sets contained in some model
term are the six single variables and the pair
\(\{\text{DrivAge}, \text{VehGas}\}\), so the representation has at most
seven nonconstant tables, including a driver-age table that corresponds
to no model term.

The base cell is driver age 40, regular fuel, vehicle age 5, bonus-malus
50, area A, and region Centre. Each level is well supported, with
between 2.5\% and 57\% of policies.

\subsection{Tables and fidelity}\label{tables-and-fidelity}

We computed the constant and the seven tables from
Equation~\ref{eq-key}. Rating every policy by table lookup reproduces
the model's prediction for all 677,991 policies, with a largest
difference of \(4 \times 10^{-15}\) on the log scale. Tables for four
variable sets with no model term, among them vehicle age with
bonus-malus and the three-way set of driver age, fuel, and area, vanish
to the same precision.

Dropping the one two-way table gives a main-effects plan. As
Section~\ref{sec-practice} predicts, it remains exact for every policy
with driver age or fuel at base, 52\% of the book, and errs elsewhere by
the omitted entry, at most 0.38 on the log scale up to age 90.

\subsection{Fitted terms against
tables}\label{fitted-terms-against-tables}

Table~\ref{tbl-example-terms} compares what the fit reports with what
the tables contain.

\begin{longtable}[]{@{}
  >{\raggedright\arraybackslash}p{(\linewidth - 6\tabcolsep) * \real{0.2500}}
  >{\raggedright\arraybackslash}p{(\linewidth - 6\tabcolsep) * \real{0.2500}}
  >{\raggedright\arraybackslash}p{(\linewidth - 6\tabcolsep) * \real{0.2500}}
  >{\raggedright\arraybackslash}p{(\linewidth - 6\tabcolsep) * \real{0.2500}}@{}}
\caption{Fitted quantities and table entries, on the log
scale.}\label{tbl-example-terms}\tabularnewline
\toprule\noalign{}
\begin{minipage}[b]{\linewidth}\raggedright
Term
\end{minipage} & \begin{minipage}[b]{\linewidth}\raggedright
Fitted quantity
\end{minipage} & \begin{minipage}[b]{\linewidth}\raggedright
Table
\end{minipage} & \begin{minipage}[b]{\linewidth}\raggedright
Relationship
\end{minipage} \\
\midrule\noalign{}
\endfirsthead
\toprule\noalign{}
\begin{minipage}[b]{\linewidth}\raggedright
Term
\end{minipage} & \begin{minipage}[b]{\linewidth}\raggedright
Fitted quantity
\end{minipage} & \begin{minipage}[b]{\linewidth}\raggedright
Table
\end{minipage} & \begin{minipage}[b]{\linewidth}\raggedright
Relationship
\end{minipage} \\
\midrule\noalign{}
\endhead
\bottomrule\noalign{}
\endlastfoot
Constant & Intercept \(-2.25\) (s.e. 0.25) & Log base rate \(-3.23\)
(s.e. 0.03) & Different \\
Area, treatment coded & Coefficients 0.089 to 0.449 & Entries 0.089 to
0.449 & Identical \\
Fuel, with by-fuel smooths & Diesel coefficient 0.298 & Diesel entry
0.145 & Different \\
Region, pooled & Region effect \(u_\ell\) &
\(u_\ell - u_{\text{Centre}}\) & Shifted \\
\end{longtable}

The base rate is 0.040 claims per year. It is not the exponentiated
intercept, 0.105, because the smooths are centred over the data and the
region effects on their mean. The intercept is also poorly determined,
since it trades off against the level of smooths that are uncertain at
sparse extremes, while the base rate is a prediction at a well-supported
cell.

Area is the familiar case of Section~\ref{sec-glm}: treatment coded with
the reference level at base, so each coefficient is a table entry. The
fuel coefficient is the gap between two centered curves. The table entry
is the Diesel relativity at the base driver age, a factor of 1.16
against the 1.35 the coefficient would suggest. The pooled region term
has no reference level, and each entry is a region's fitted effect less
that of the base region.

\subsection{Mix independence}\label{mix-independence-1}

To see what dependence on the book looks like, we held the model fixed
and drew ten biased resamples of 10,000 policies, tilted at random on
driver age, fuel, bonus-malus, and area. Average driver age ranges from
36 to 69 across them, and the share of diesel from 4\% to 82\%. On each
we computed the partial relativity of every variable: the model's
average prediction over the resample with the variable set to a level,
divided by the same average with the variable at base.

\begin{figure}[H]

\centering{

\pandocbounded{\includegraphics[keepaspectratio]{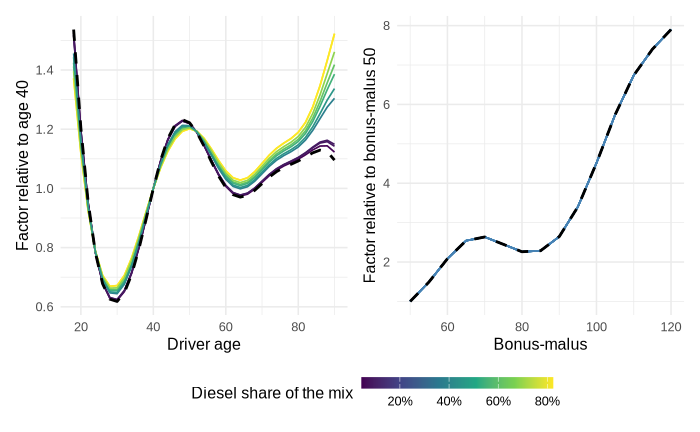}}

}

\caption{\label{fig-example-mix}Partial relativities on ten biased
resamples (thin lines) and the base-anchored table (dashed). Left:
driver age, which shares a model term with fuel. Right: bonus-malus,
which shares none.}

\end{figure}

The base-anchored tables are the same on every resample, since no book
enters Equation~\ref{eq-key}. The partial relativities are not
(Figure~\ref{fig-example-mix}). For driver age they spread by up to 0.31
on the log scale and for fuel by 0.10. The Diesel partial relativity
rises from 1.17 to 1.28 as the average driver age of the resample
increases. For vehicle age, bonus-malus, area, and region the spread is
below \(10^{-15}\), and the partial relativities coincide with the
base-anchored tables.

This is the pattern the term structure predicts. With a log link, a
variable that shares no term with any other contributes a factor that
comes out of the average and cancels in the ratio. Driver age and fuel
share a term, so the average does not factor, and the result depends on
how the other variable is distributed in the book.

The example shows what the representation does with a fitted model. It
says nothing about whether this model is the right one for these data.

\section{Practical scope and limitations}\label{sec-practice}

\subsection{Exactness and table
complexity}\label{exactness-and-table-complexity}

The construction exists for any function on the specified domain, but an
arbitrary \(p\)-variable model may require all \(2^p-1\) nonconstant
tables, including high-order interactions. Existence and exact
reconstruction alone do not make that representation convenient to
inspect or file.

When \(y\) is a sum of terms involving small variable sets, the
term-wise formula limits the possible nonzero tables to subsets of those
sets. This statement concerns the scale being decomposed. For a
multiplicative plan that scale is \(\log\mu\). A low-order additive
structure for \(\mu\) need not remain low-order after taking its
logarithm.

A table entry for \(S\) uses \(2^{|S|}\) baseline evaluations in the
direct formula; evaluations can be reused across entries and tables.
This is a local computation count, not a guarantee that enumerating an
entire plan is inexpensive.

\subsection{Model adequacy, base choice, and
support}\label{model-adequacy-base-choice-and-support}

The tables inherit the fitted model's predictions. They do not establish
credibility, correct misspecification, or turn model contrasts into
causal effects. Model validation and actuarial judgment remain
necessary. The distinction between fitting and representation also
allows uncertainty estimation, regularization, and credibility
procedures to be handled at the model stage.

Base choice determines the interpretation of the factors. Re-expressing
a fixed prediction function at a different anchor changes the tables but
preserves every prediction. This is different from changing reference
coding and refitting a model. Holmes and Casotto (2025, sec. 3.4.1,
p.~24) note that changing a categorical base in a penalized fit can
change its predictions. The invariance claimed here is conditional on
retaining the same fitted function.

Choosing base levels with substantial support can aid interpretation,
but high marginal exposure at each chosen level does not ensure that
their joint base cell or all required hybrid cells are well supported.
The construction evaluates combinations
\((\mathbf{x}_R,\mathbf{b}_{-R})\) that may be rare, absent, or
impossible in the intended population. Their validity and the model's
behavior there require explicit consideration.

\subsection{Mix independence and overall rate
level}\label{mix-independence-and-overall-rate-level}

Mix independence is conditional on both the model and the anchor.
Refitting after a change in business mix can change the model and hence
the tables. Updating a base-selection rule can likewise change the
anchor.

The population average of a fixed prediction function can change as the
book changes even when its tables do not. A constant level adjustment
\(c>0\) multiplies the base rate by \(c\) and leaves the nonconstant
multiplicative factors unchanged. Such calibration is separate from the
baseline decomposition. Chalk et al. (2026, sec. 3.7, p.~25) likewise
distinguish the overall rate level from classification relativities.

\subsection{Intentionally restricted
plans}\label{intentionally-restricted-plans}

Suppose a plan retains components indexed by a family \(\mathcal{K}\),
including the constant component, and drops the others. Its
additive-scale error is exactly the sum of the omitted components:

\[
y(\mathbf{x})-\widetilde y(\mathbf{x})
=
\sum_{S\notin\mathcal{K}}g_S(\mathbf{x}_S).
\]

If all tables through order \(k\) are retained, the restriction identity
shows that the plan remains exact for every policy with at most \(k\)
off-base variables. This is a statement about baseline faces of the
function, not a guarantee of small error across the book.

If the sum of the absolute omitted components is at most \(\epsilon\) at
a policy, then its log-scale error is at most \(\epsilon\) and its
multiplicative prediction ratio lies between \(e^{-\epsilon}\) and
\(e^\epsilon\). Several individually small omitted tables can
accumulate, so their combined effect must be assessed.

The tables can therefore support model comparison and decisions about
interaction complexity. Their magnitudes can be summarized over a
declared domain or portfolio. Portfolio weighting belongs to that
summary and does not alter the unweighted table entries.

\section{Conclusion}\label{conclusion}

The passage from a fitted loss model to rating tables is an allocation
problem as well as a prediction problem. Fidelity and lookup by indexed
variables leave freedom to move effects between tables. Requiring every
table to be neutral whenever any of its variables is at base removes
that freedom.

The anchored decomposition supplies the unique representation under
these conditions. It can be calculated directly from predictions, its
entries have explicit baseline-relative interpretations, and it needs no
reference portfolio once the fitted model and base cell are fixed. The
familiar GLM construction is recovered whenever the fitted terms already
satisfy the same conditions.

The result gives a common language for coefficient-based and
model-agnostic rating tables. Its practical value depends on the
adequacy of the model, the support for the chosen baseline comparisons,
and the number and order of the tables required. These considerations
remain distinct from the exact existence and uniqueness result.

In particular, model fitting and rating representation can use different
parameterizations. A model can be fitted using the coding,
regularization, and smoothing methods suited to estimation, then
expressed as baseline-relative rating tables by the same construction.

Imposing the base conditions during estimation could make the fitted
terms themselves the rating tables. The interaction of such constraints
with penalties, partial pooling, and hierarchical estimation is a
separate question for future work.

\section*{References}\label{references}
\addcontentsline{toc}{section}{References}

\phantomsection\label{refs}

\appendix

\section{Deriving the Construction}\label{sec-appendix-a}

\subsection{Formal Statement}\label{formal-statement}

Nothing in the key result depends on the link function or on how the
model happens to be written as a sum (or products) of terms. In this
section we state and prove it for an arbitrary function
\(y(\mathbf{x})\). If \(y\) is a log-link model the tables multiply; if
\(y\) is on the identity scale they add.

\begin{theorem}[Anchored
Decomposition]\protect\hypertarget{thm-anchored}{}\label{thm-anchored}

Let \(y(\mathbf{x})\) be any function of
\(\mathbf{x} = (x_1, \dots, x_p)\) and let \(\mathbf{b}\) be a base
cell. For each set of variables \(S \subseteq [p]\) define

\begin{equation}\phantomsection\label{eq-general}{
g_S(\mathbf{x}_S) \;=\; \sum_{R \subseteq S} (-1)^{|S| - |R|}\, y(x_R, b_{-R}) .
}\end{equation}

Then

\begin{enumerate}
\def\labelenumi{\arabic{enumi}.}
\tightlist
\item
  The tables reproduce the model:
  \(y(\mathbf{x}) = \sum_{S \subseteq [p]} g_S(\mathbf{x}_S)\) for every
  \(\mathbf{x}\);
\item
  Each \(g_S\) is local, i.e.~it depends only on the variables in \(S\);
\item
  Each table is base neutral: \(g_S(\mathbf{x}_S) = 0\) whenever
  \(x_i = b_i\) for some \(i \in S\);
\end{enumerate}

and the \(g_S\) are the only functions with these three properties.

\end{theorem}

The motivation is the quantity a rating plan has to deliver: the change
from the base policy to a given policy,
\(y(\mathbf{x}) - y(\mathbf{b})\), broken into increments that each
belong to a specific set of variables.

\subsection{Operators}\label{operators}

To prove Theorem~\ref{thm-anchored}, we will use methods and notation
from the literature on functional decomposition, especially Kuo et al.
(2010).

Define two operators on any function \(F(\mathbf{x})\):

\[ \mathbb{B}_i F(\mathbf{x}) = F(\mathbf{x})\big|_{x_i = b_i}, \qquad \Delta_i = \mathbb{I} - \mathbb{B}_i , \]

where \(\mathbb{I}\) is the identity (leaves \(F\) unchanged),
\(\mathbb{B}_i\) sets variable \(i\) to its base value, and \(\Delta_i\)
measures the change in \(F\) between the actual value of \(x_i\) and its
base value:

\[ \Delta_i F \;=\; F(x_1, \dots, x_i, \dots, x_p) - F(x_1, \dots, b_i, \dots, x_p). \]

And note that \(\mathbb{B}_i F = F(x_1, \dots, b_i, \dots, x_p)\) is
still a function of the other variables.

For a set \(S\) write \(\mathbb{B}_S = \prod_{i \in S}\mathbb{B}_i\),
\(\Delta_S = \prod_{i \in S}\Delta_i\), and
\(\mathbb{B}_{-S} = \prod_{j \notin S}\mathbb{B}_j\) for ``set every
variable outside \(S\) to base.''

\textbf{Properties.}

\emph{Linearity.}
\(\mathbb{B}_i(F + H) = \mathbb{B}_i F + \mathbb{B}_i H\), hence
\(\Delta_i(F + H) = \Delta_i F + \Delta_i H\).

\emph{Commutativity across variables.} Operators acting on different
variables commute:
\(\mathbb{B}_i\mathbb{B}_j = \mathbb{B}_j\mathbb{B}_i\),
\(\mathbb{B}_i\Delta_j = \Delta_j\mathbb{B}_i\),
\(\Delta_i\Delta_j = \Delta_j\Delta_i\), for \(i \neq j\).

\emph{Pass-through.} If \(F\) does not depend on \(x_j\), setting
\(x_j\) changes nothing: \(\mathbb{B}_j F = F\). Therefore

\[ \Delta_j F = F - F = 0 \qquad \text{if } F \text{ does not depend on } x_j . \]

In particular, for a term \(f_T\) and \(j \notin T\):

\begin{itemize}
\item
  \(\Delta_j\) kills any such term
\item
  \(\mathbb{B}_j\) leaves it unaltered
\end{itemize}

\emph{Idempotence:} Composition is read right to left. Once \(x_i\) has
been set to base there is no \(x_i\) left to act on, so

\[ \mathbb{B}_i\mathbb{B}_i = \mathbb{B}_i . \]

Consequently

\[ \mathbb{B}_i\Delta_i = \mathbb{B}_i - \mathbb{B}_i\mathbb{B}_i = 0, \qquad \Delta_i\mathbb{B}_i = 0, \qquad \Delta_i\Delta_i = \Delta_i . \]

Differencing a variable and then setting it to base gives zero, because
the difference is zero at the base.

\emph{Locality in operator form.} ``\(g_S\) depends only on its own
variables'' is exactly

\[ \Delta_j\, g_S = 0 \qquad \text{for every } j \notin S . \]

\emph{Base neutrality in operator form.} ``\(g_S\) is zero whenever one
of its own variables is at base'' is exactly

\[ \mathbb{B}_i\, g_S = 0 \qquad \text{for every } i \in S . \]

\emph{An expansion identity.} Since
\(\mathbb{B}_k + \Delta_k = \mathbb{I}\) for every variable, multiply
these together over all variables and expand:

\begin{equation}\phantomsection\label{eq-expansion}{ \mathbb{I} \;=\; \prod_{k=1}^{p} (\mathbb{B}_k + \Delta_k) \;=\; \sum_{S \subseteq [p]} \mathbb{B}_{-S}\,\Delta_S . }\end{equation}

Each of the \(2^p\) terms chooses \(\mathbb{B}_k\) or \(\Delta_k\) for
every variable; \(S\) is the set of variables that got \(\Delta\), and
the operators commute, so the term is \(\mathbb{B}_{-S}\Delta_S\). The
\(S = \emptyset\) term is \(\prod_k \mathbb{B}_k\), which evaluates at
the base cell. Moving it across,

\begin{equation}\phantomsection\label{eq-baseline-identity}{ \mathbb{I} - \prod_k \mathbb{B}_k \;=\; \sum_{S \neq \emptyset} \mathbb{B}_{-S}\,\Delta_S . }\end{equation}

For \(p = 2\):
\(\mathbb{I} - \mathbb{B}_1\mathbb{B}_2 = \mathbb{B}_2\Delta_1 + \mathbb{B}_1\Delta_2 + \Delta_1\Delta_2\).

Equation~\ref{eq-baseline-identity} is especially important because its
left side is the operator that produces the log relativity of a policy
to the base policy:

\[
\Big(\mathbb{I} - \prod_k \mathbb{B}_k\Big)\, y \;=\; y(\mathbf{x}) - y(\mathbf{b}) \;=\; \log \frac{\mu(\mathbf{x})}{\mu(\mathbf{b})} .
\]

The right side splits that relativity into one increment for each
nonempty set of variables. These increments are the tables:
\(g_S = \mathbb{B}_{-S}\Delta_S\, y\), so that

\[
\log \frac{\mu(\mathbf{x})}{\mu(\mathbf{b})} = \sum_{S \neq \emptyset} g_S(\mathbf{x}_S),
\qquad
\frac{\mu(\mathbf{x})}{\mu(\mathbf{b})} = \prod_{S \neq \emptyset} r_S(\mathbf{x}_S) .
\]

\subsection{Proof of the Theorem}\label{proof-of-the-theorem}

\begin{proof}
\textbf{There is only one candidate.} Suppose tables \(g_{S'}\) exist
with the three properties,\footnote{We index the sum by \(S'\) because
  \(S\) is about to be used for the one table we isolate.} so that

\begin{equation}\phantomsection\label{eq-suppose}{ y(\mathbf{x}) \;=\; \sum_{S' \subseteq [p]} g_{S'}(x_{S'}) . }\end{equation}

Pick one set \(S\) and apply \(\mathbb{B}_{-S}\Delta_S\) to both sides.
Two operator properties decide what happens to each table on the right:

\begin{enumerate}
\def\labelenumi{\arabic{enumi}.}
\tightlist
\item
  \(\Delta_i\) zeroes any function that does not depend on \(x_i\), and
  by locality \(g_{S'}\) depends only on the variables in \(S'\). So
  \(\Delta_S\, g_{S'} = 0\) unless \(S \subseteq S'\).
\item
  \(\mathbb{B}_i\) zeroes any table that does depend on \(x_i\), by base
  neutrality. So \(\mathbb{B}_{-S}\, g_{S'} = 0\) unless \(S'\) contains
  no variable outside \(S\), i.e.~unless \(S' \subseteq S\).
\end{enumerate}

Together, \(\mathbb{B}_{-S}\Delta_S\, g_{S'} = 0\) unless
\(S \subseteq S'\) and \(S' \subseteq S\), i.e.~unless \(S' = S\). The
one surviving table is unchanged: by base neutrality
\(\mathbb{B}_i\, g_S = 0\) for \(i \in S\), so each
\(\Delta_i = \mathbb{I} - \mathbb{B}_i\) leaves \(g_S\) alone, and by
locality \(\mathbb{B}_{-S}\) passes through because \(g_S\) does not
depend on variables outside \(S\). Therefore

\begin{equation}\phantomsection\label{eq-recipe}{ g_S \;=\; \mathbb{B}_{-S}\,\Delta_S\, y . }\end{equation}

If tables with the three properties exist, they must be these.

\textbf{The candidate works.} Now define \(g_S\) by
Equation~\ref{eq-recipe} and check the properties.

\begin{enumerate}
\def\labelenumi{\arabic{enumi}.}
\tightlist
\item
  By the expansion identity Equation~\ref{eq-expansion},
  \(y = \sum_{S} \mathbb{B}_{-S}\Delta_S\, y = \sum_{S} g_S\).
\item
  \(\mathbb{B}_{-S}\) sets every variable outside \(S\) to a constant,
  so \(g_S\) depends only on \(\mathbf{x}_S\).
\item
  For \(i \in S\),
  \(\mathbb{B}_i\, g_S = \mathbb{B}_{-S}\,\Delta_{S \smallsetminus \{i\}}\,(\mathbb{B}_i\Delta_i)\, y = 0\).
\end{enumerate}

So the tables exist and are unique.

\textbf{Explicit form.} Expanding the product of differences,

\[ \Delta_S = \prod_{i \in S} (\mathbb{I} - \mathbb{B}_i) = \sum_{R \subseteq S} (-1)^{|S| - |R|}\, \mathbb{B}_{S \smallsetminus R}, \]

where \(R\) is the set of variables in \(S\) left alone. Since
\(\mathbb{B}_{-S}\mathbb{B}_{S \smallsetminus R} = \mathbb{B}_{-R}\),

\[ g_S(\mathbf{x}_S) \;=\; \sum_{R \subseteq S} (-1)^{|S| - |R|}\, \mathbb{B}_{-R}\, y \;=\; \sum_{R \subseteq S} (-1)^{|S| - |R|}\, y(x_R, b_{-R}) , \]

which is Equation~\ref{eq-general}.
\end{proof}

To see how the \(g_S\) relate to the \(f_T\), substitute
\(y = \sum_{T \in \mathcal{T}} f_T\). By linearity the operators act on
one term at a time; \(\Delta_S f_T = 0\) unless \(S \subseteq T\), and
\(\mathbb{B}_j f_T = f_T\) for \(j \notin T\). So

\begin{equation}\phantomsection\label{eq-recipe-terms}{ g_S \;=\; \sum_{T \in \mathcal{T},\; T \supseteq S} \mathbb{B}_{T \smallsetminus S}\,\Delta_S\, f_T \;=\; \sum_{T \in \mathcal{T},\; T \supseteq S}\; \sum_{R \subseteq S} (-1)^{|S| - |R|}\, f_T(x_R, b_{T \smallsetminus R}) . }\end{equation}


\begin{CSLReferences}{1}{0}
\bibitem[\citeproctext]{ref-aaa1980riskclassification}
American Academy of Actuaries. 1980. {``Risk Classification Statement of
Principles.''} American Academy of Actuaries.
\url{https://actuary.org/wp-content/uploads/2025/05/journal_1980.pdf}.

\bibitem[\citeproctext]{ref-anderson2007guide}
Anderson, Duncan, Sholom Feldblum, Claudine Modlin, Doris Schirmacher,
Ernesto Schirmacher, and Neeza Thandi. 2007. {``A Practitioner's Guide
to Generalized Linear Models.''}

\bibitem[\citeproctext]{ref-bailey1960twostudies}
Bailey, Robert A., and LeRoy J. Simon. 1960. {``Two Studies in
Automobile Insurance Ratemaking.''} \emph{Proceedings of the Casualty
Actuarial Society} 47: 1--19.
\url{https://www.casact.org/sites/default/files/database/proceed_proceed60_60001.pdf}.

\bibitem[\citeproctext]{ref-balter2026basetables}
Balter, Ariel. 2026. {``{base-anchored-rating-tables}: Code and
Supplementary Analysis for {`{A} Base-Anchored Representation of Fitted
Loss Models'}.''} GitHub repository.
\url{https://github.com/abalter/base-anchored-rating-tables}.

\bibitem[\citeproctext]{ref-bordt2023shapley}
Bordt, Sebastian, and Ulrike von Luxburg. 2023. {``From {Shapley} Values
to Generalized Additive Models and Back.''} In \emph{Proceedings of the
26th International Conference on Artificial Intelligence and
Statistics}, 206:709--45. {Proceedings of Machine Learning Research}.
\url{https://proceedings.mlr.press/v206/bordt23a.html}.

\bibitem[\citeproctext]{ref-ca2026priorapproval}
California Department of Insurance. 2026. \emph{Prior Approval Rate
Application Filing Instructions}. November 2, 2026. Sacramento, CA.
\url{https://www.insurance.ca.gov/0250-insurers/0800-rate-filings/0200-prior-approval-factors/upload/PriorAppRateFilingInstructions.pdf}.

\bibitem[\citeproctext]{ref-chalk2026glms}
Chalk, Alan, David Deacon, Montserrat Guillen, and Max Martinelli. 2026.
\emph{From {GLMs} to Comprehensive Insurance Pricing: Techniques and
Challenges}. CAS Monograph Series 16. Casualty Actuarial Society.
\url{https://www.casact.org/publications-research/publications/flagship-publications/cas-monographs/monograph-no-16}.

\bibitem[\citeproctext]{ref-dutang2024casdatasets}
Dutang, Christophe, and Arthur Charpentier. 2024. {``{CASdatasets}:
Insurance Datasets.''} R package version 1.2-0.
\url{https://doi.org/10.57745/P0KHAG}.

\bibitem[\citeproctext]{ref-goldburd2025glm}
Goldburd, Mark, Anand Khare, Dan Tevet, and Dmitriy Guller. 2025.
\emph{Generalized Linear Models for Insurance Rating}. 2nd ed. CAS
Monograph Series 5. Casualty Actuarial Society.

\bibitem[\citeproctext]{ref-goldstein2015peeking}
Goldstein, Alex, Adam Kapelner, Justin Bleich, and Emil Pitkin. 2015.
{``Peeking Inside the Black Box: Visualizing Statistical Learning with
Plots of Individual Conditional Expectation.''} \emph{Journal of
Computational and Graphical Statistics} 24 (1): 44--65.
\url{https://doi.org/10.1080/10618600.2014.907095}.

\bibitem[\citeproctext]{ref-hiabu2023unifying}
Hiabu, Munir, Joseph T. Meyer, and Marvin N. Wright. 2023. {``Unifying
Local and Global Model Explanations by Functional Decomposition of Low
Dimensional Structures.''} In \emph{Proceedings of the 26th
International Conference on Artificial Intelligence and Statistics},
206:7040--60. {Proceedings of Machine Learning Research}.
\url{https://proceedings.mlr.press/v206/hiabu23a.html}.

\bibitem[\citeproctext]{ref-holmes2025lasso}
Holmes, Thomas, and Mattia Casotto. 2025. \emph{Penalized Regression and
Lasso Credibility}. CAS Monograph Series 13. Casualty Actuarial Society.

\bibitem[\citeproctext]{ref-kuo2010decompositions}
Kuo, Frances Y., Ian H. Sloan, Grzegorz W. Wasilkowski, and Henryk
Woźniakowski. 2010. {``On Decompositions of Multivariate Functions.''}
\emph{Mathematics of Computation} 79 (270): 953--66.
\url{https://doi.org/10.1090/S0025-5718-09-02319-9}.

\bibitem[\citeproctext]{ref-lengerich2020purifying}
Lengerich, Benjamin, Sarah Tan, Chun-Hao Chang, Giles Hooker, and Rich
Caruana. 2020. {``Purifying Interaction Effects with the Functional
{ANOVA}: An Efficient Algorithm for Recovering Identifiable Additive
Models.''} In \emph{Proceedings of the Twenty Third International
Conference on Artificial Intelligence and Statistics}, 108:2402--12.
{Proceedings of Machine Learning Research}.
\url{https://proceedings.mlr.press/v108/lengerich20a.html}.

\bibitem[\citeproctext]{ref-naic2011stateinsurance}
National Association of Insurance Commissioners. 2011. {``State
Insurance Regulation.''} Kansas City, MO: White paper.
\url{https://content.naic.org/sites/default/files/inline-files/topics_white_paper_hist_ins_reg.pdf}.

\bibitem[\citeproctext]{ref-naic2025modelreview}
---------. 2025. \emph{{NAIC} Model Review Manual}. Adopted by the
Casualty Actuarial and Statistical (C) Task Force, November 4, 2025.
\url{https://content.naic.org/sites/default/files/inline-files/NAIC\%20Model\%20Review\%20Manual__\%20adopted\%20by\%20CASTF\%2011.04.25_0.pdf}.

\bibitem[\citeproctext]{ref-noll2020casestudy}
Noll, Alexander, Robert Salzmann, and Mario V. Wüthrich. 2020. {``Case
Study: {French} Motor Third-Party Liability Claims.''} SSRN working
paper, Innovation Practice eJournal.
\url{https://doi.org/10.2139/ssrn.3164764}.

\bibitem[\citeproctext]{ref-sobol1969}
Sobol', I. M. 1969. \emph{Mnogomernye kvadraturnye formuly i funktsii
{K}haara}. Moscow: Nauka.

\bibitem[\citeproctext]{ref-sundararajan2020many}
Sundararajan, Mukund, and Amir Najmi. 2020. {``The Many Shapley Values
for Model Explanation.''} In \emph{Proceedings of the 37th International
Conference on Machine Learning}, 119:9269--78. {Proceedings of Machine
Learning Research}.
\url{https://proceedings.mlr.press/v119/sundararajan20b.html}.

\bibitem[\citeproctext]{ref-werner2010basic}
Werner, Geoff, and Claudine Modlin. 2010. \emph{Basic Ratemaking}. 4th
ed. Casualty Actuarial Society.

\bibitem[\citeproctext]{ref-wood2011fast}
Wood, S. N. 2011. {``Fast Stable Restricted Maximum Likelihood and
Marginal Likelihood Estimation of Semiparametric Generalized Linear
Models.''} \emph{Journal of the Royal Statistical Society (B)} 73 (1):
3--36. \url{https://doi.org/10.1111/j.1467-9868.2010.00749.x}.

\end{CSLReferences}
\end{document}